\ifdefined\pdfminorversion\pdfminorversion=7\relax\fi
\documentclass[aps,10pt,floatfix,prl,twocolumn,superscriptaddress]{revtex4-1}
\usepackage{amssymb}
\usepackage{amsfonts}
\usepackage{bbm}
\usepackage{mathrsfs}
\usepackage{graphics,graphicx,epsfig,bm,amsmath,amsthm,amssymb}
\usepackage{bm}
\usepackage{bbm}
\usepackage{longtable}
\usepackage{multirow}
\usepackage{array}
\usepackage{color}
\usepackage{cases}
\usepackage{booktabs }
\usepackage[usenames,dvipsnames]{xcolor}

\usepackage{xcolor}
\usepackage[none]{hyphenat}
\usepackage{float}
\usepackage{amsmath}
\usepackage[a4paper,colorlinks=true,
linkcolor=blue,citecolor=blue,
pdfauthor={ },
pdftitle={ },
pdfsubject={ },
pdfkeywords={ }]{hyperref}
\usepackage{setspace}

\begin{document}

\title{Experimental search for sub-peV dark photons via underground SQUID magnetometers}

\author{Jian Zhang}
\affiliation{Laboratory of Spin Magnetic Resonance, School of Physical Sciences, Anhui Province Key Laboratory of Scientific Instrument Development and Application, University of Science and Technology of China, Hefei 230026, China}

\author{Runqi Kang}
\affiliation{Laboratory of Spin Magnetic Resonance, School of Physical Sciences, Anhui Province Key Laboratory of Scientific Instrument Development and Application, University of Science and Technology of China, Hefei 230026, China}
\affiliation{Hefei National Laboratory, University of Science and Technology of China, Hefei 230088, China}

\author{Man Jiao}
\affiliation{Institute for Advanced Study in Physics, Institute of Quantum Sensing and School of Physics, Zhejiang University, Hangzhou 310027, China}
\affiliation{Institute of Quantum Sensing, Institute of Fundamental and Transdisciplinary Research and Zhejiang Key Laboratory of R\&D and Application of Cutting-edge Scientific Instruments, Zhejiang University, Hangzhou 310058, China}

\author{Shumin Yu}
\affiliation{State Key Laboratory of Materials for Integrated Circuits, Shanghai Institute of Microsystem and Information Technology, Chinese Academy of Sciences, Shanghai 200050, China}

\author{Guofeng Zhang}
\affiliation{State Key Laboratory of Materials for Integrated Circuits, Shanghai Institute of Microsystem and Information Technology, Chinese Academy of Sciences, Shanghai 200050, China}
\affiliation{University of Chinese Academy of Sciences, Beijing 100049, China}

\author{Longqing Qiu}
\affiliation{State Key Laboratory of Materials for Integrated Circuits, Shanghai Institute of Microsystem and Information Technology, Chinese Academy of Sciences, Shanghai 200050, China}
\affiliation{University of Chinese Academy of Sciences, Beijing 100049, China}

\author{Yue Zhao}
\affiliation{Department of Physics and Jockey Club Institute for Advanced Study, The Hong Kong University of Science and Technology, Hong Kong S.A.R., P.R. China}
\author{Yifeng Pei}
\affiliation{Shanghai Key Laboratory of Superconductor Integrated Circuit Technology, Shanghai Institute of Microsystem and Information Technology, Chinese Academy of Sciences, Shanghai 200050, China}
\affiliation{University of Chinese Academy of Sciences, Beijing 100049, China}
\author{Liangliang Rong}
\email{rong\_elec@mail.sim.ac.cn}
\affiliation{University of Chinese Academy of Sciences, Beijing 100049, China}
\affiliation{Shanghai Key Laboratory of Superconductor Integrated Circuit Technology, Shanghai Institute of Microsystem and Information Technology, Chinese Academy of Sciences, Shanghai 200050, China}
\affiliation{SIM United Superconducting Technology Co., Ltd. Shanghai 201800, China}

\author{Xing Rong}
\email{xrong@zju.edu.cn}
\affiliation{Institute of Quantum Sensing, Institute of Fundamental and Transdisciplinary Research and Zhejiang Key Laboratory of R\&D and Application of Cutting-edge Scientific Instruments, Zhejiang University, Hangzhou 310058, China}
\affiliation{State Key Laboratory of Ocean Sensing and School of Physics, Zhejiang University, Hangzhou 310058, China}

\date{December 8, 2026}

\begin{abstract}
  
  The dark photon is a compelling dark matter candidate predicted by numerous extensions to the Standard Model. 
  Here we report an experimental search for dark photons utilizing an underground magnetometer system
    based on superconducting quantum interference devices (SQUIDs).
  A monochromatic magnetic field is expected to be excited by the dark photon field in the Earth transducer
    and measured by two-axis SQUID magnetometers in two underground laboratories located in Huainan (HNDUL) and Jinan (TSDUL).
  In the 50$\sim$270 Hz frequency range, the unshielded noise floors at HNDUL and TSDUL were approximately 10 and 50 fT/Hz$^{1/2}$, respectively.
  The SQUID magnetometers recorded 213 h of data at HNDUL and 211.5 h at TSDUL.
  With these data, we established constraints on the kinetic mixing of dark photons in the mass range 0.2$\sim$1.1 peV,
    surpassing previous terrestrial constraints in the same mass range by 4$\sim$5 orders of magnitude.
  This work demonstrates the great potential of underground experiments in dark photon searches,
    and the approach can be extended to axion searches in the future.

\end{abstract}

\maketitle

Dark matter is among the top mysteries in particle physics and astrophysics \cite{1906Poincare,1987Trimble,2010Feng,2018Bertone,2020Filippi}.
Although the existence of dark matter is supported by plentiful astronomical observations,
  the nature of dark matter remains unknown \cite{1933Zwicky,2003Refregier,2010Pospelov,2011Komatsu}.
The dark photon is a compelling candidate for dark matter that appears naturally in many extensions to the Standard Model \cite{1986Holdom1,1986Holdom2,2009Goodsell,2009Abazov,2021Searight}.
It is a massive spin-1 boson, and couples to the Standard Model via the following Lagrangian:
\begin{equation}
  \mathcal{L}  = - \frac{1}{4}V_{\mu\nu}^{2} - \frac{1}{2}m_{A'}^{2}A'_{\mu}A'^{\mu} + \frac{\chi}{2}F_{\mu\nu}V^{\mu\nu},
  \label{Lagrangian}
\end{equation}
  where $F_{\mu\nu} = \partial_{\mu}A_{\nu} - \partial_{\nu}A_{\mu}$ and $V_{\mu\nu} = \partial_{\mu}A'_{\nu} - \partial_{\nu}A'_{\mu}$ are 
  the field tensors of photons and dark photons, respectively,
  $A_{\mu}$ and $A'_{\mu}$ are their corresponding gauge fields,
  $m_{A'}$ is the mass of the dark photon, and $\chi$ is the kinetic mixing, through which the dark photon interacts with the ordinary photon \cite{1984Galison,1986Holdom1,1986Holdom2}.
The dark photon mass, $m_{A'}$, is a free parameter that can take a wide range of values, while the kinetic mixing $\chi$ can be very small.
These two features render the search for the dark photon an extremely challenging task.

Over the past several decades, dark photons with the mass larger than peV have been densely searched for through haloscopes\cite{1983Sikivie,1985Sikivie,2021Caputo}.
Various experiments and projects have been conducted around the world, including ADMX, QUAX, HAYSTAC, SHANHE, MADMAX, BRASS-p, QUALIPHIDE, and FUNK
  \cite{2022Cervantes1,2021Alesini,2017Brubaker,2024Tang,2020Gelmini,2023Bajjali,2023Ramanathan,2020Andrianavalomahefa}.
In this type of experiments, the dark photon field is converted into monochromatic magnetic or electric fields in boundary conditions
  that have the dimensions comparable with the wavelength of the dark photon field,
  such as microwave cavities or metal mirrors.
The dark-photon-induced magnetic or electric fields are then measured by detectors with high sensitivity, such as Josephson parametric amplifiers or microwave single photon detector.
Superconducting qubits have also been employed in dark photon searches as sensors, frequency tuners, or auxiliary systems for state preparation
  \cite{2021Dixit,2024Agrawal,2021Backes,2025Zheng,2025Zhao,2025Nakazono,2025Kang}.
Nevertheless, sub-peV dark photons are rarely explored since the corresponding electromagnetic wavelengths exceed 1000 km,
  making conventional wavelength-scale cavities or metal mirrors impractical.

Recently, it has been proposed that Earth, together with the ionosphere, can serve as an extremely large cavity, i.e., the Earth transducer \cite{2021Fedderke}.
In this transducer, the dark photon field can be effectively converted into magnetic fields.
Based on this idea, some groups analyzed the data among the datasets collected by magnetometer stations (such as the SuperMAG stations and the Eskdalemuir Observatory) 
  in the past tens of years,
  and established constraints on dark photons below 50 Hz \cite{2023Sulai,2024Friel,2026Nomura,2026Nishizawa}.
However, limited by the sampling rate of the data provided by these stations, constraints above 50 Hz were inaccessible for this type of studies.
This type of dark photon searches also suffers from low sensitivity.
Although many magnetometers with sensitivity being several fT/Hz$^{1/2}$ have been demonstrated inside multilayer magnetic shields,
  such shields would heavily suppress the dark-photon-induced magnetic signal and would thus be unsuitable for dark photon searches based on the Earth transducer.
As a result, the magnetic sensitivity in Earth-transducer-based dark photon searches is typically limited by environmental noise to hundreds of pT/Hz$^{1/2}$.

\begin{figure}
  \centering
  \includegraphics[width=1\columnwidth]{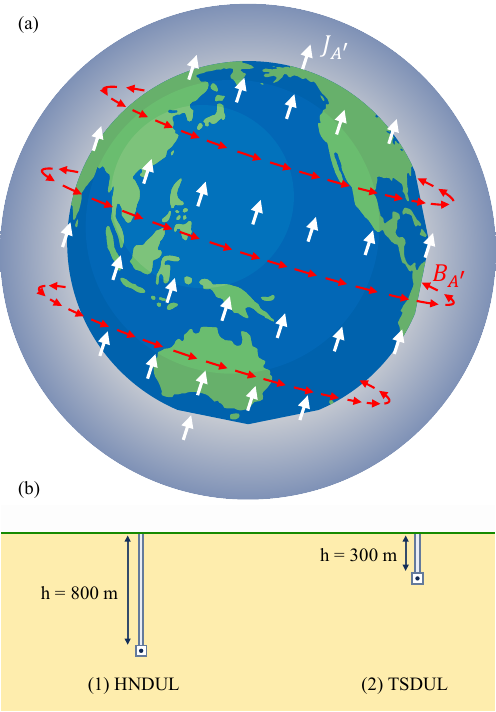}
  \caption
  {
    (a) Principle of the dark photon searching experiment.
    The surface of Earth and the lower bound of the ionosphere form the conductive boundary condition of a spherical shell cavity, i.e., the Earth transducer.
    Tangential magnetic field (red arrows) is excited by the oscillating effective current density (white arrows) due to the dark photon field.
    (b) Schematic diagram of the dark photon searching experiment.
    The two laboratories, HNDUL and TSDUL, are separated by 395 km and located 800 m and 300 m underground, respectively.
  }
  \label{Figure1}
\end{figure}

\begin{figure}
  \centering
  \includegraphics[width=1\columnwidth]{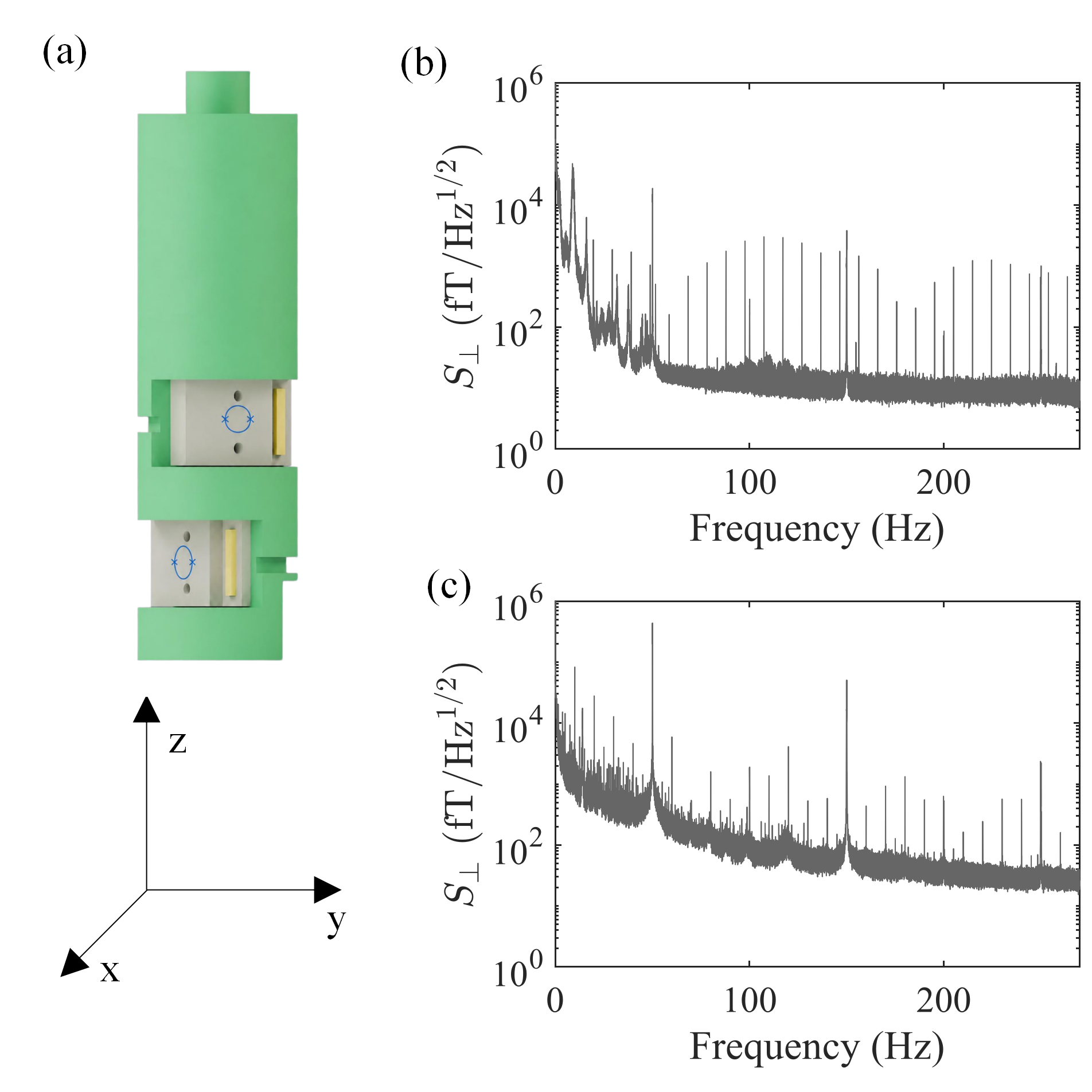}
  \caption{ 
      (a) Schematic of the two-axis SQUID magnetometer.
      (b) Horizontal magnetic sensitivity at HNDUL.
      (c) Horizontal magnetic sensitivity at TSDUL.
      At HNDUL and TSDUL, the noise floors are 10 fT/Hz$^{1/2}$ and 50 fT/Hz$^{1/2}$, respectively.
      Peaks in the spectra are due to the power supplies for electric devices and local industrial facilities
      (see Appendix~\ref{app:B}).
  }
  \label{Figure2}
\end{figure}

In this work, we constructed an underground system with SQUID magnetometers located at two different places in China:
  two deep-underground laboratories located in Huainan and Jinan, respectively.
Taking advantage of the high sensitivity of SQUID magnetometers and the underground condition of the selected observation points,
  an unshielded magnetic sensitivity from 10 fT/Hz$^{1/2}$ to 100 fT/Hz$^{1/2}$
  has been realized at frequencies ranging from 50 Hz to 270 Hz.
We measured the possible magnetic field induced by the dark photon field in the Earth transducer for 424.5 hours,
  and established the most stringent terrestrial constraints on the kinetic mixing in the frequency range 50$\sim$270 Hz,
  corresponding to the dark photon mass range 0.207$\sim$1.117 peV.
The constraints surpass the previous terrestrial results by 4$\sim$5 orders of magnitude.

\begin{figure*}
  \centering
  \includegraphics[width=2\columnwidth]{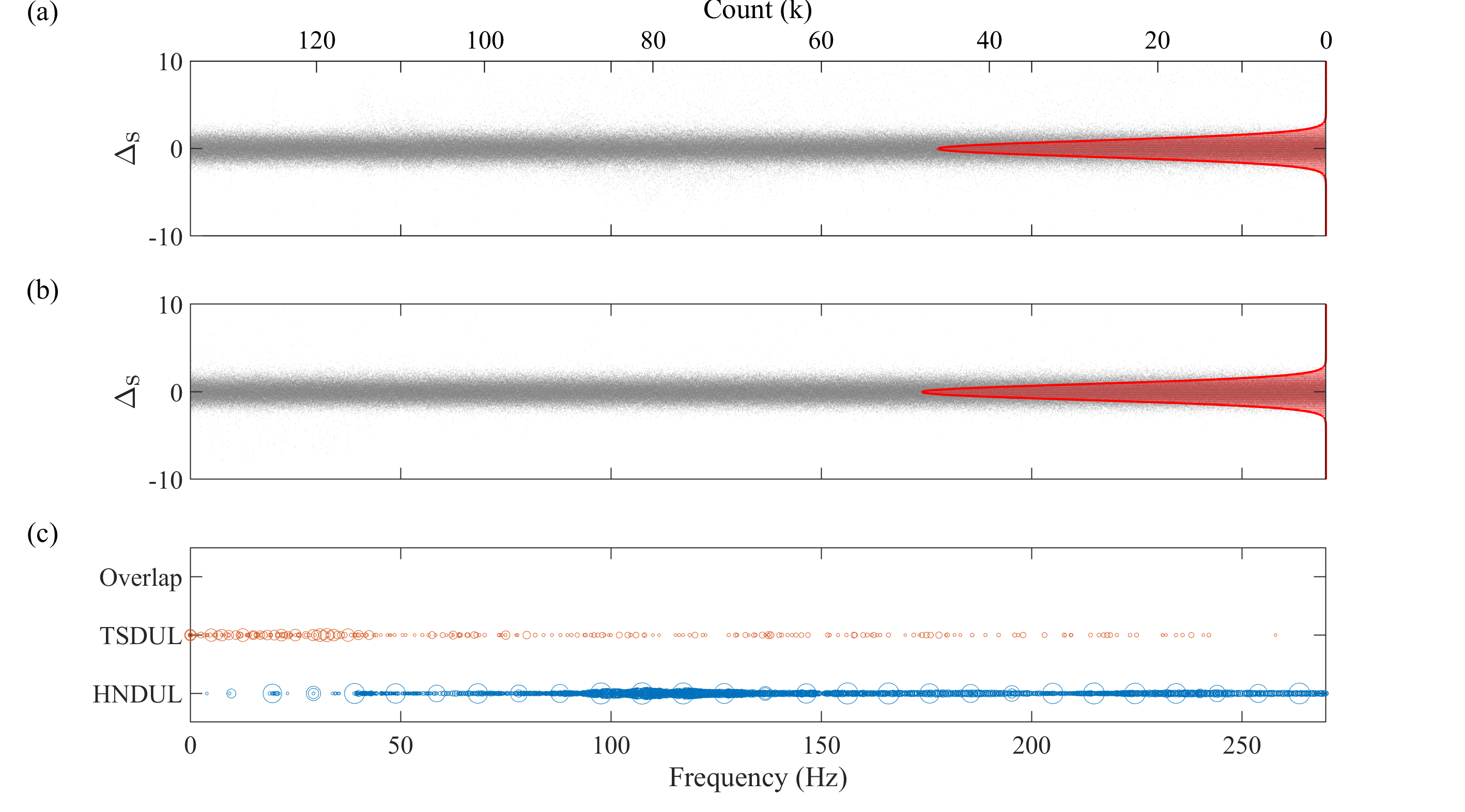}
  \caption{
        (a) Standardized average power excess at HNDUL. (b) Standardized average power excess at TSDUL.
            The standardized power excess data and their counts are plotted as gray dots and red bars, respectively.
            The red lines are the fitting results of the counts to Gaussian distributions.
        (c) Dark photon candidates identified from the standardized power excess spectra at the two observation points.
            Local dark photon candidates at HNDUL and TSDUL are shown as blue and orange circles, respectively.
            The positions and sizes of the circles represent the frequency and standardized average power excess of each candidate, respectively.
            No global dark photon candidate has been found, i.e., there is no overlap between the two sets of local dark-photon candidates.
  }
  \label{Figure3}
\end{figure*}

The principle of the Earth transducer is illustrated in Fig. \ref{Figure1} (a).
The Lagrangian \ref{Lagrangian} results in a modified Ampere-Maxwell law in vacuum, $\nabla\times\bm{B}-\partial_{t}\bm{E} = \bm{J}_{A'}$,
  where $\bm{J}_{A'}$ is a homogeneous effective current density due to the dark photon field,
  as the white arrows in Fig. \ref{Figure1} (a) show.
In the astrophysically motivated dark matter halo model, 
  $\bm{J}_{A'} = \chi m_{A'}^{2}A'\bm{\widehat{n}}e^{-im_{A'}t}$,
  where $A' = \sqrt{2\rho_{A'}}/m_{A'}$ is the amplitude of the dark photon field, 
  $\rho_{A'}$ is the local dark photon density\cite{2014Read},
  and $\bm{\widehat{n}}$ is the direction vector of the dark photon field.
As the red arrows in Fig. \ref{Figure1} (a) show,
  this effective current density can induce a real magnetic field $\bm{B}_{A'}$ in the nonconducting interlayer between Earth and the ionosphere,
  \begin{equation}
    \bm{B}_{A'} = \zeta\chi m_{A'}R_{\rm e}\sqrt{\rho_{A'}}\bm{\widehat{\phi}},
    \label{induced-field}
  \end{equation}
  where $R_{\rm e}$ is the radius of Earth, 
  $\bm{\widehat{\phi}}$ is the azimuthal unit vector in the spherical coordinate with its z-axis defined by $\bm{\widehat{n}}$,
  and $\zeta$ is a correction coefficient introduced by the Earth transducer\cite{2021Fedderke}.
Note that the polarization of dark photons is unknown, i.e., $\bm{\widehat{n}}$ is a random vector.
As a result, the direction of the magnetic field $\bm{B}_{A'}$ is always parallel to the surface of Earth but with an unknown orientation.
Therefore, to measure $\bm{B}_{A'}$, two-axis magnetometers with the sensitive axes aligned horizontally are necessary.
Figure \ref{Figure2} (a) shows our SQUID magnetometer.
The two sensitive axes are orthogonal to each other.
Horizontal alignment of the sensitive axes was checked with smartphone level apps in both laboratories, with indicated deviations from horizontal of no more than 1°.

In order to distinguish local environmental noises and a global dark-photon-induced magnetic field, 
  we deployed two two-axis SQUID magnetometers at two places with low magnetic noises:
  (1) HuaiNan Deep Underground Laboratory (HNDUL) and (2) TaiShan Deep Underground Laboratory (TSDUL),
  as Fig. \ref{Figure1}(b) shows.
The magnetometers were deployed 800 m and 300 m underground, respectively.
Although this causes attenuation of the dark photon signal, $\bm{B}_{A'}\rightarrow \eta\bm{B}_{A'}$,
  the ratio of the dark-photon signal to the environmental noises still benefits from the much more strongly attenuated vibration noises and magnetic noises due to human activities\cite{2023Wang,2025Ren,2026Qiu}.

The attenuation factor for the dark-photon-induced magnetic field $\eta$ can be calculated as
\begin{equation}
  \eta = \exp[-\int_{0}^{h} \frac{1}{\delta(h)}dh],
  \label{underground-attenuation}
\end{equation}
  where $h$ is the depth from the Earth surface, 
  $\delta(h) = \sqrt{2\rho(h)/(\omega\mu)}$ is the skin depth at $h$, 
  $\rho(h)$ is the earth resistivity at $h$, 
  and $\omega$ is the signal frequency.
At both observation points, the attenuation factor varies from 0.295 to 0.059 as the frequency goes from 50 Hz to 270 Hz
  (see Appendix~\ref{app:A}).

We measured the horizontal environmental magnetic noises $S_{\perp} = \sqrt{S_{\rm NS}+S_{\rm EW}}$ at both observation points with the SQUID magnetometers,
  where $S_{\rm NS}$ and $S_{\rm EW}$ are magnetic noises in the north-south direction and the east-west direction, respectively.
The results are shown in Fig. \ref{Figure2} (b) and (c).
At HNDUL, the magnetic noises at several hundred Hertz are around 10 fT/Hz$^{1/2}$,
  while at TSDUL, the magnetic noises above 50 Hz are in the range from 50 fT/Hz$^{1/2}$ to 100 fT/Hz$^{1/2}$.
Note that the typical sensitivity of a SQUID magnetometer is a few fT/Hz$^{1/2}$, so our sensitivity is predominantly limited by the environment\cite{2020Wang}.

In order to search for the magnetic field induced by dark photons,
  we performed long-term observation at both points.
At HNDUL and TSDUL, magnetic field data were recorded for 213 hours and 211.5 hours, respectively.
The sampling rate was set to 600 Hz.
The collected data were cut into 30-min pieces and converted to frequency-domain power spectra.
Note that all spectra were truncated at 270 Hz since the imperfection of the anti-aliasing filter of our data acquisition system
  resulted in a suppression on the signals above 270 Hz.
As the frequency bin of each spectrum was 0.6 mHz while the linewidth of a dark photon signal is below 0.27 mHz,
  any potential dark photon signal would appear at only one frequency point.
Theoretically, a dark photon signal would appear as a power excess over the noise power, 
  so only the power excess spectra rather than the noise power itself is of concern. 
The power excess spectra were obtained by applying a Savitzky-Golay (SG) filter to each noise power spectrum \cite{1964Savitzky}. Details of the data processing are given in Appendix~\ref{app:C}.
By combining the power excess spectra at each observation point with the weighted average formula, 
  and normalizing the average power excess $\Delta_{\rm a}$ to their uncertainties $\sigma_{\rm a}$, 
  the standardized average power excess spectra $\Delta_{\rm s} = \Delta_{\rm a}/\sigma_{\rm a}$ at the two observation points were obtained separately, as Fig. \ref{Figure3} (a) and (b) show.
The power excess at each frequency point are shown in gray dots.

Here we select 3.719 as the signal-to-noise ratio threshold for a local dark photon candidate,
  i.e., once the standardized power excess is larger than 3.719, 
  it is labeled as a local dark photon candidate.
This threshold corresponds to a one-sided cumulative probability of 99.99\%.
As the dark photon search was performed in an unshielded condition,
  fake dark photon candidates are very prone to be caused by environmental noises.
The key point to distinguishing a dark-photon-induced magnetic field from environmental noises is that,
  most environmental noises are localized in a specific place,
  while a dark-photon-induced magnetic field should be global.
Therefore, only if a dark photon candidate at a certain frequency appeared at both observation points, 
  it would be preserved as a global dark photon candidate.
Otherwise, it would be considered as an environmental noise and rejected.
To check the presence of any candidate dark photon signal in our results, 
  the standardized power residuals are counted, 
  as illustrated by the red bars in Fig. \ref{Figure3} (a) and (b).
They followed a Gaussian distribution, as the red fitting lines show.
Figure \ref{Figure3} (c) plots the local dark photon candidates at HNDUL and TSDUL as hollow circles.
The positions of the circles represent the candidate frequencies,
  while the sizes of the circles indicate the corresponding standardized average power excesses $\Delta_{\rm s}$.
There were 3362 and 661 local dark photon candidates identified at HNDUL and TSDUL, respectively.
However, none of them appeared in both observation points.
Therefore, all candidates were rejected and an exclusion of dark photons below 270 Hz can be established from our results.

The calculation of constraints on the kinetic mixing $\chi$ follows the Bayesian method developed in the ADMX experiment \cite{2022Cervantes2}. See Appendix~\ref{app:D} for the calculation.
Figure \ref{Figure4} shows the results below 270 Hz, corresponding to the dark photon mass below 1.1 peV.
The blue line is the constraints on the kinetic mixing with a confidence level of 95$\%$.
The gray regions refer to the parameter space excluded by previous terrestrial experiments \cite{2023Sulai,2024Friel,2026Nomura,2024Jiang}.
Compared to them, our study achieved an improvement of 4$\sim$5 orders of magnitude in the mass range 0.2$\sim$1.1 peV.
Cosmological constraints are shown as gray dashed lines \cite{2020Caputo,2020Witte,2025Arsenadze,2024McCarthy}.
Note that although some of them are very strong, terrestrial dark photon searching experiments are still essential and unique complementary to them, 
  since these cosmology constraints are model-dependent and can be moderated or escaped under some conditions \cite{2020McDermott,2025Cyncynates}.

\begin{figure}
  \centering
  \includegraphics[width=1\columnwidth]{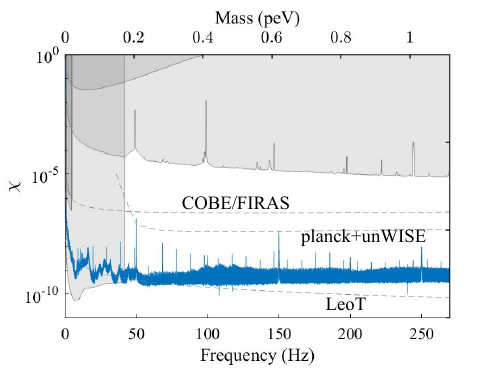}
  \caption{
    Constraints on the kinetic mixing between dark photons and ordinary photons.
    Constraints on the kinetic mixing obtained in this work with a confidence level of 95\% are plotted as the blue line.
    The gray regions refer to the parameter space excluded by previous studies: Eskdalemuir, AMAILS, SuperMAG, and SNIPE.
    Cosmological constraints are shown as gray dashed lines.
  }
  \label{Figure4}
\end{figure}

In summary, we report an experimental search for dark photon dark matter in the sub-peV mass range via an underground distributed SQUID magnetometer system.
Two-axis SQUID magnetometers were deployed at two underground observation points, 
  which suppressed environmental noises and resulted in an improved signal-to-noise ratio of dark photons.
The sensitivity of the SQUID magnetometers achieved a sub-100-fT/Hz$^{1/2}$ level.
Our results have established the most stringent terrestrial constraints of the kinetic mixing in the studied mass range,
  surpassing previous results by 4$\sim$5 orders of magnitude.
This work demonstrates the great potential of underground experiments in dark matter searches.
In the future, the underground distributed SQUID magnetometer system can also be used for axion searches 
  with information on the higher multipoles of the geomagnetic field and carefully selected observation points \cite{2024Bloch,2026Nishizawa}.

This work was supported by NSFC (Grants No. T2388102), the Quantum Science and Technology-National Science and Technology Major Project (2021ZD0302200),
  and the National Science and Technology Major Project for Deep Earth Probe and Mineral Resources Exploration (Grant No. 2024ZD1002700, 2024ZD1004100). 
X. R. thanks the support by the Major Frontier Research Project of the University of Science and Technology of China (Grant No. LS9990000002).
M. J. acknowledges support by the Major Science and Technology Projects of Zhejiang Province(2025C01040).
Y.Z. acknowledges support from the Research Grants Council of Hong Kong through the General Research Fund 16303026.
We thank Prof. Yun Wang and Prof. Ke Yang for providing excellent supports during SQUID magnetic observations at HNDUL and TSDUL, and Jiaxi Yan for the assistance in the experiment.

J. Z. and R. K. contributed equally to this work.

\clearpage
\appendix
\section{Attenuation factor for the dark-photon-induced magnetic field}\label{app:A}
The dark-photon-induced magnetic field is attenuated by the ground above the observation points because the ground is not a perfect insulator.
The electrical resistivity of the ground at the two observation points has been measured in previous studies \cite{2024HongChelushan,2026ChangEzhuang}.
The propagation of the dark-photon-induced magnetic field in the ground can be characterized by the skin depth
$\delta(h) = \sqrt{2\rho(h)/(\omega\mu)}$, where $h$ is the depth below the Earth's surface, $\rho(h)$ is the electrical resistivity at depth $h$,
$\omega$ is the angular frequency, and $\mu$ is the magnetic permeability.
For a thin layer extending from $h$ to $h+\Delta h$, the magnetic-field amplitude is multiplied by $\exp[-\Delta h/\delta(h)]$.
The total attenuation factor from the Earth's surface to an observation point at depth $H$ is
\begin{equation}
    \eta = \lim_{\Delta h \to 0} \prod_i \exp\left[-\frac{\Delta h}{\delta(h_i)}\right]
    = \exp\left[-\int_0^H \frac{\mathrm{d}h}{\delta(h)}\right].
    \label{eta}
\end{equation}
\begin{figure}[H]
    \centering
    \includegraphics[width=1\linewidth]{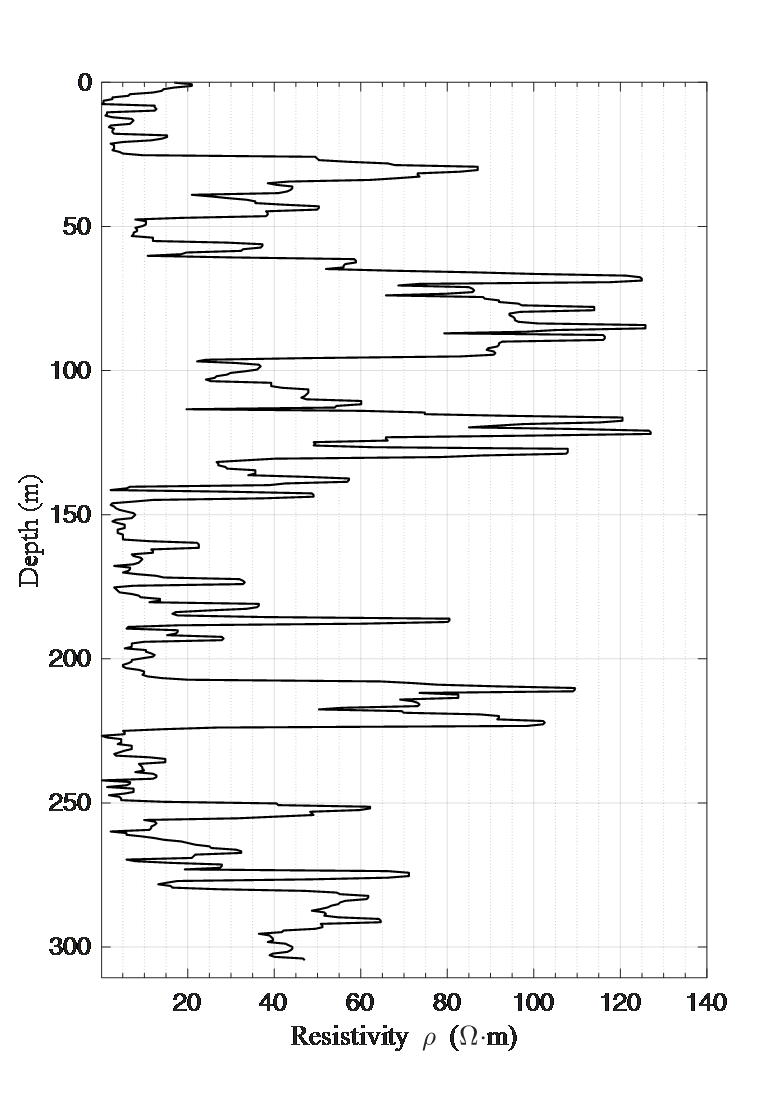}
    \caption{
    Borehole resistivity measured at Ezhuang, Jinan.
    Picture taken from Ref. \cite{2026ChangEzhuang}.
    }
    \label{FigureS1}
\end{figure}

\begin{figure}
    \centering
    \includegraphics[width=1\linewidth]{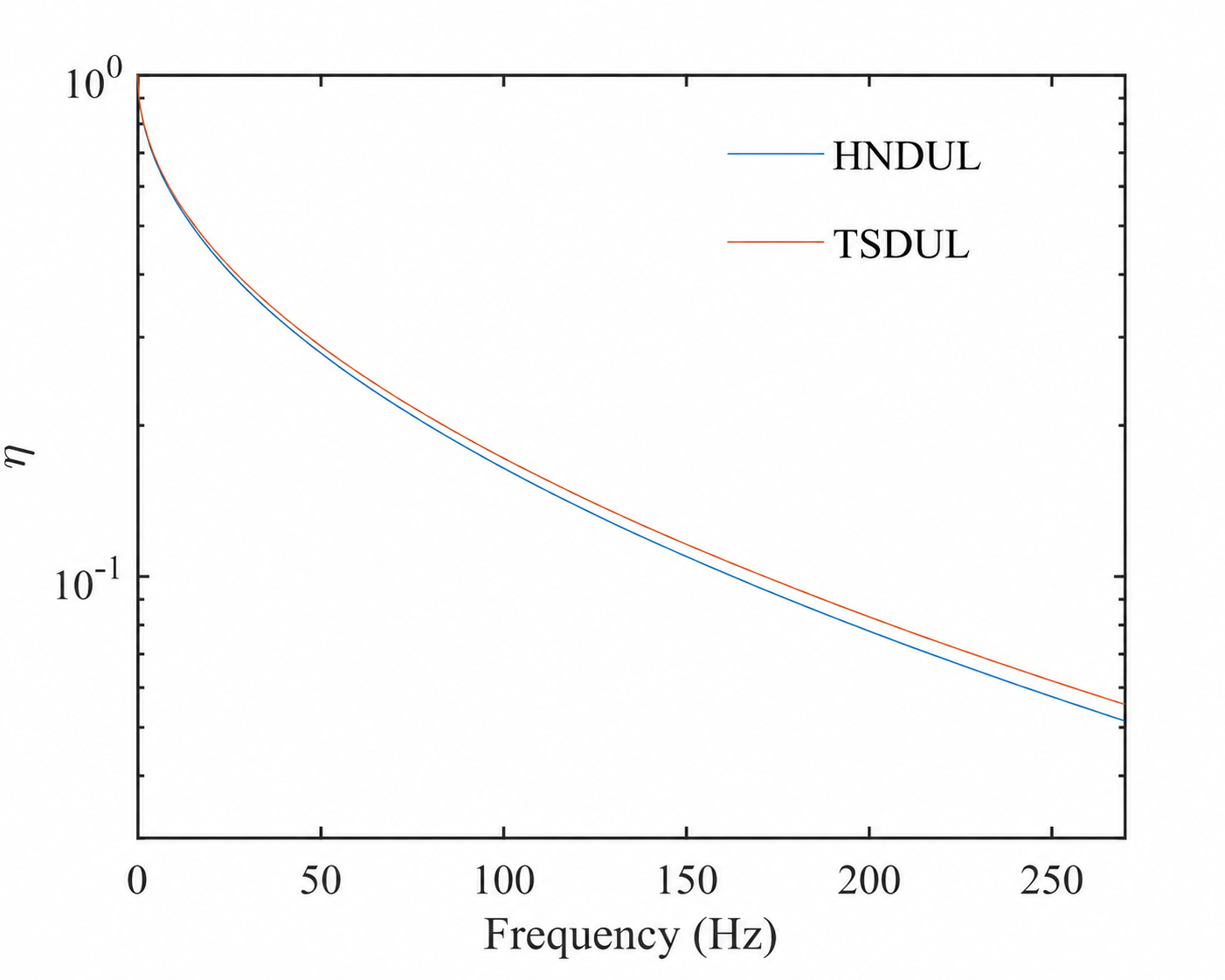}
    \caption{Frequency dependence of the attenuation factor at HNDUL (blue) and at TSDUL (orange)}
    \label{FigureS2}
\end{figure}

For the observation point HNDUL, we choose a conservative lower bound on the ground electric resistivity \cite{2024HongChelushan},
\begin{equation}
    \rho(h) = 
    \begin{cases}
        5\ \Omega\cdot\textrm{m},\ h<20\ \textrm{m}\\
        100\ \Omega\cdot\textrm{m},\ h>20\ \textrm{m}
    \end{cases}
\end{equation}
For the observation point TSDUL, we take the electric resistivity data measured from \cite{2026ChangEzhuang}, as shown in Fig. \ref{FigureS1}.
The calculated attenuation factors at HNDUL and TSDUL are shown in Fig. \ref{FigureS2} as the blue and orange lines, respectively.

\section{Instrumental peaks in the magnetic spectra}\label{app:B}
\begin{table}[htp]
    \centering
    \renewcommand\arraystretch{1}
    \begin{tabular}{c c c | c}
        \hline
        {     }&{ HNDUL}&{     }&{  TSDUL}\\
        \cline{1-4}
        { 19.5 Hz}&{ 50.0 Hz}&{ 51.6 Hz}&{ 10.0 Hz}\\
		{ 29.3 Hz}&{100.1 Hz}&{154.7 Hz}&{ 14.0 Hz}\\
		{ 39.1 Hz}&{150.1 Hz}&{257.9 Hz}&{ 20.0 Hz}\\
		{ 48.8 Hz}&{200.1 Hz}&{        }&{ 25.0 Hz}\\
		{ 58.6 Hz}&{250.2 Hz}&{        }&{ 30.0 Hz}\\
		{ 68.4 Hz}&{        }&{        }&{ 40.0 Hz}\\
		{ 78.1 Hz}&{        }&{        }&{ 50.0 Hz}\\
		{ 87.9 Hz}&{        }&{        }&{ 60.0 Hz}\\
		{ 97.7 Hz}&{        }&{        }&{ 70.0 Hz}\\
		{107.4 Hz}&{        }&{        }&{ 80.0 Hz}\\
		{117.2 Hz}&{        }&{        }&{ 90.0 Hz}\\
		{127.0 Hz}&{        }&{        }&{100.1 Hz}\\
		{136.7 Hz}&{        }&{        }&{110.0 Hz}\\
		{146.5 Hz}&{        }&{        }&{120.0 Hz}\\
		{156.3 Hz}&{        }&{        }&{130.0 Hz}\\
		{166.0 Hz}&{        }&{        }&{140.0 Hz}\\
		{175.8 Hz}&{        }&{        }&{150.0 Hz}\\
		{185.5 Hz}&{        }&{        }&{160.0 Hz}\\
		{195.3 Hz}&{        }&{        }&{170.0 Hz}\\
		{205.1 Hz}&{        }&{        }&{180.0 Hz}\\
		{214.8 Hz}&{        }&{        }&{190.0 Hz}\\
		{224.6 Hz}&{        }&{        }&{200.1 Hz}\\
		{234.4 Hz}&{        }&{        }&{210.0 Hz}\\
		{244.1 Hz}&{        }&{        }&{220.0 Hz}\\
		{253.9 Hz}&{        }&{        }&{230.1 Hz}\\
		{263.7 Hz}&{        }&{        }&{240.1 Hz}\\
		{        }&{        }&{        }&{250.2 Hz}\\
		{        }&{        }&{        }&{260.1 Hz}\\
        \hline
    \end{tabular}
    \caption{Frequencies of instrumental peaks.}
    \label{Table1}
\end{table}

The discrete peaks in Fig.~\ref{Figure2} are attributed to power supplies of electric instruments,
    as their frequencies exhibit clear harmonic structures.
The frequencies of these peaks are listed in Table~\ref{Table1}.
Most of the frequencies can be fitted by a few proportional functions.
The HNDUL data indicate three proportional functions:
\begin{equation}
    \begin{aligned}
        f_{\textrm{HNDUL}}^{(1)} = 50.0n~\textrm{Hz}, n=1,2,3,\dots\\
        f_{\textrm{HNDUL}}^{(2)} = 9.8n~\textrm{Hz}, n=1,2,3,\dots\\
        f_{\textrm{HNDUL}}^{(3)} = 51.6n~\textrm{Hz}, n=1,3,5,\dots\\
    \end{aligned}
\end{equation}
The dominant harmonic series in the TSDUL data is
    $f_{\textrm{TSDUL}}=10n~\textrm{Hz}, n=1,2,3,\dots$.

\section{Data processing}\label{app:C}

\begin{figure}
    \centering
    \includegraphics[width=1\linewidth]{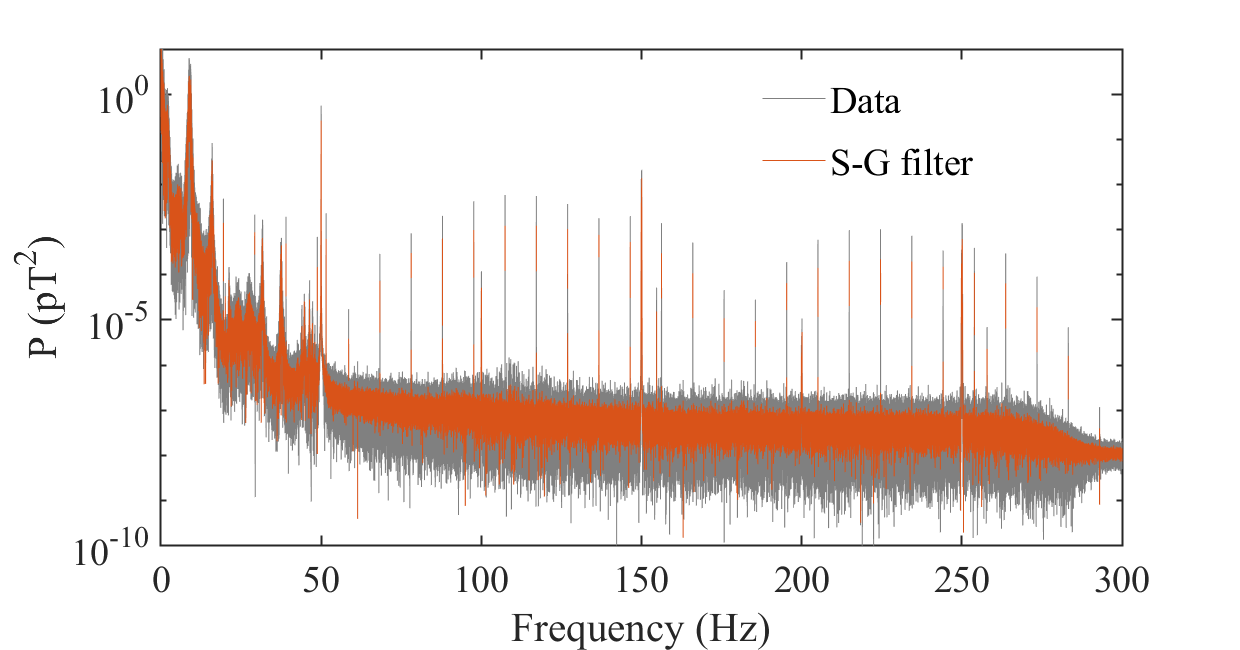}
    \caption{Noise power (gray dots) and SG filter (orange line).}
    \label{FigureS4}
\end{figure}

The data processing follows a method similar to that reported by ADMX-Orpheus \cite{2022Cervantes2}.
Here we show the process of the data from HNDUL as an example.
The time-domain data with a sampling rate of 600 Hz were first cut into 426 30-min pieces.
Fourier transformation was then applied to each piece,
    resulting in 426 raw frequency-domain power spectra.
The frequency bin width of each spectrum was therefore 0.6 mHz.
Figure \ref{FigureS4} shows one of the raw power spectra.
According to the Nyquist-Shannon sampling theorem, the upper frequency bound of the raw power spectra was 300 Hz.
However, as Figure \ref{FigureS4} shows, signals above 270 Hz are suppressed, so we truncated the spectra at 270 Hz for subsequent analysis.

\begin{figure}
    \centering
    \includegraphics[width=1\linewidth]{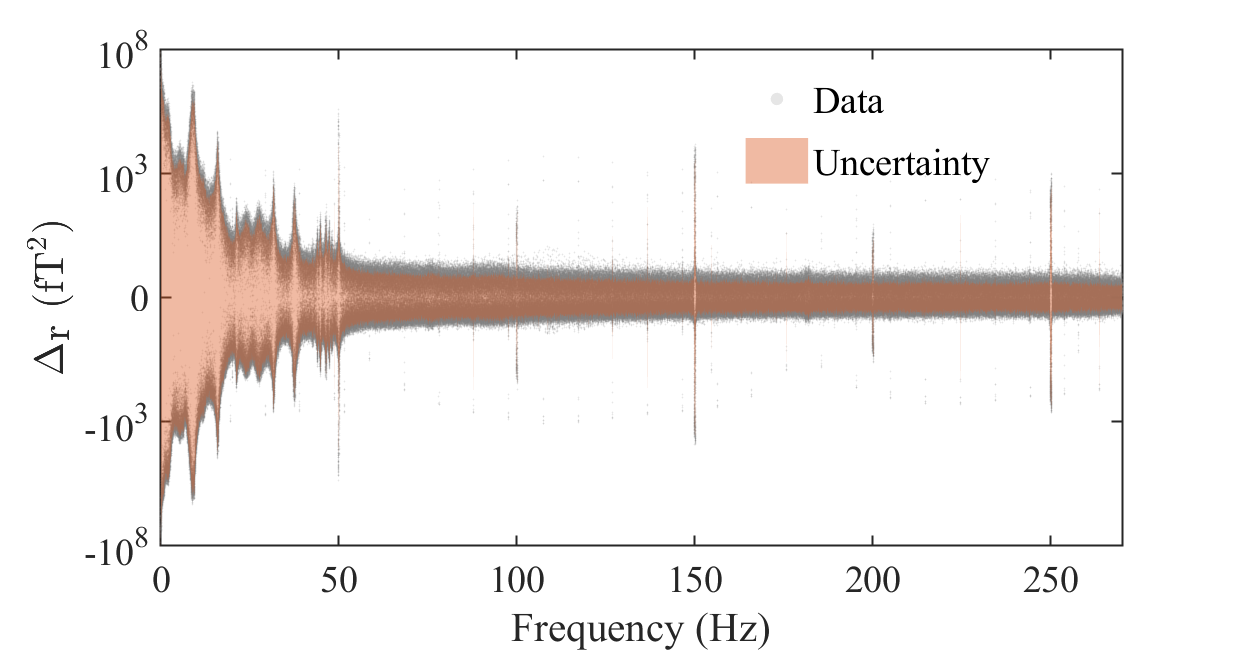}
    \caption{Power excess (gray dots) and their uncertainties (orange ribbon).}
    \label{FigureS5}
\end{figure}

In the frequency range 0$\sim$270 Hz, the linewidth of a dark photon signal is in the range 0$\sim$0.27 mHz.
Therefore, a dark photon signal would appear as a power excess at a single frequency point in the power spectra.
To get power excess spectra, 
    SG filters $P_{\rm SG}$ were applied to each raw power spectrum, as the orange line in Fig. \ref{FigureS4} shows.
The power excess spectra were calculated as 
\begin{equation}
    \Delta_{\rm r} = P - P_{\rm SG},
\end{equation}
    as shown in Fig. \ref{FigureS5}.

\begin{figure}
    \centering
    \includegraphics[width=1\linewidth]{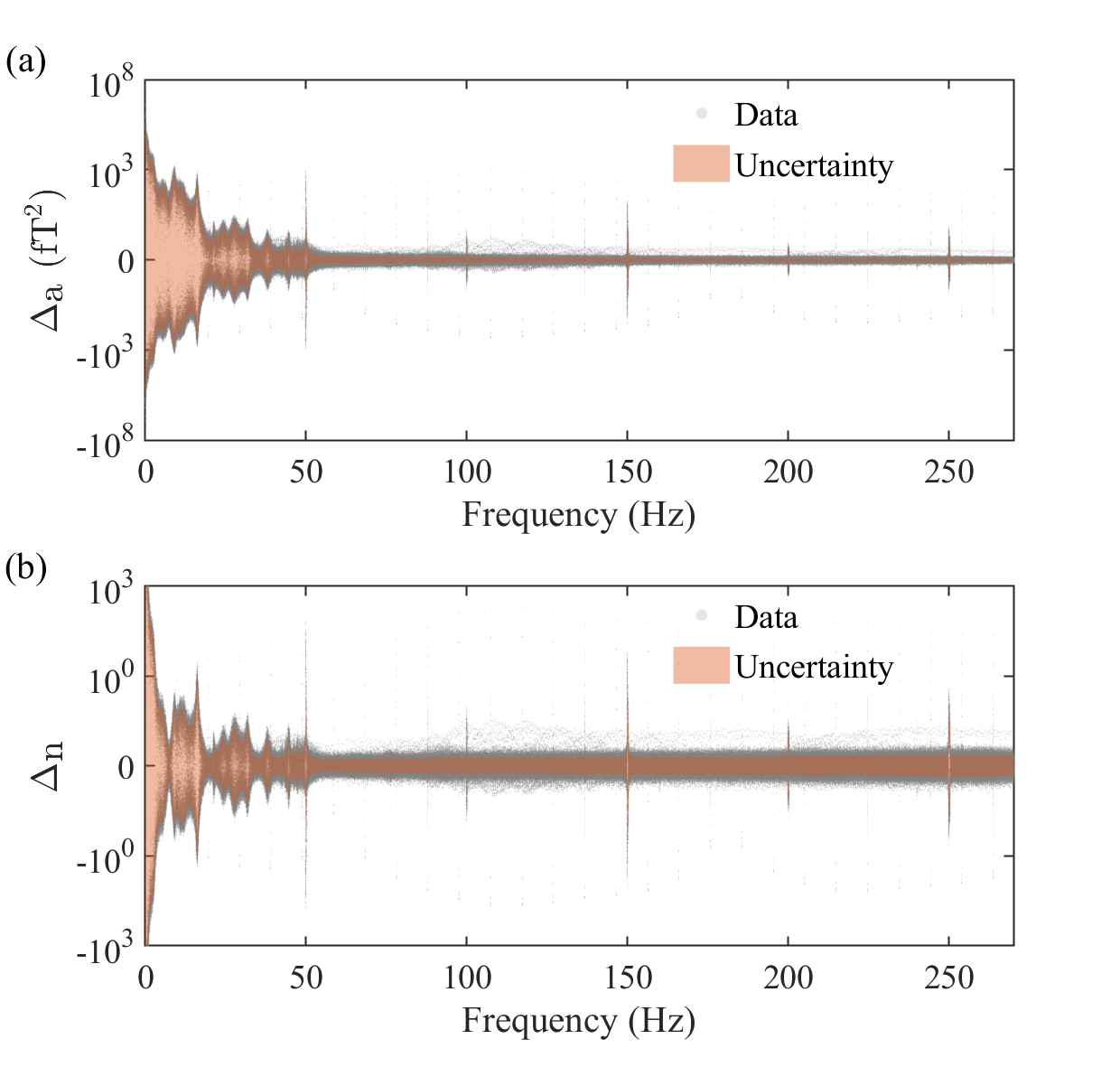}
    \caption{(a) Average power excess (gray dots) and their uncertainties (orange ribbon).
             (b) Normalized power excess (gray dots) and their uncertainties (orange ribbon)}
    \label{FigureS6}
\end{figure}

All power excess spectra were combined into an average power excess spectrum through the weighted average formula,
\begin{equation}
  \Delta_{\rm a} = \frac{\sum_{i}\frac{\Delta_{\rm r;i}}{\sigma_{\rm r;i}^{2}}}{\sum_{i}\frac{1}{\sigma_{\rm r;i}^{2}}},\ \ \ \ 
  \sigma_{\rm a} = \sqrt{\frac{1}{\sum_{i}\frac{1}{\sigma_{\rm r;i}^{2}}}},
  \label{Eq10}
\end{equation}
    where $\Delta_{\rm r,i}$ is the i-th raw power excess spectrum,
    and $\sigma_{\rm r,i}$ is the corresponding uncertainty.
The average power excess spectrum is then normalized to the local dark-photon-induced power at HNDUL with $\chi_{\rm ref}=10^{-8}$,
    \begin{equation}
        \Delta_{\rm n} = \frac{\Delta_{\rm a}}{\eta^{2}B_{A'}^{2}(\chi_{\rm ref}=10^{-8})}.
    \end{equation}
Figure \ref{FigureS6}(a) and (b) show the average power excess spectrum and the normalized power excess spectrum of HNDUL, respectively.

\begin{figure}
    \centering
    \includegraphics[width=1\linewidth]{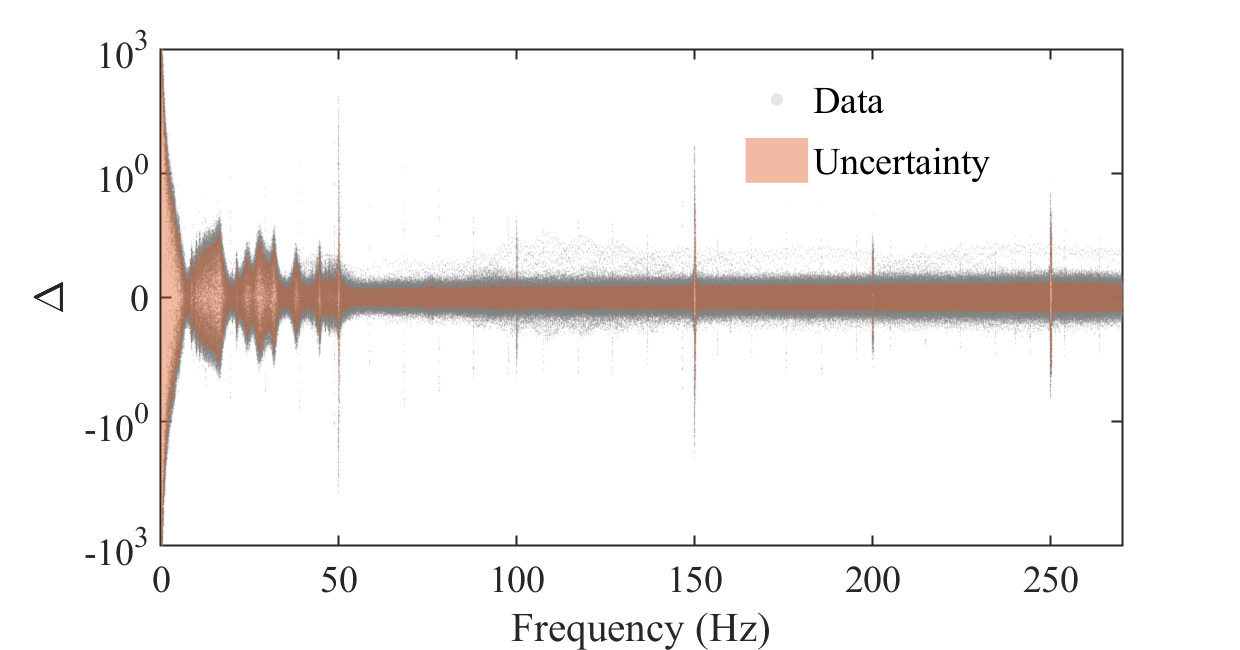}
    \caption{Combined power excess (gray dots) and their uncertainties (orange ribbon).}
    \label{FigureS7}
\end{figure}

\section{Bayesian analysis}\label{app:D}

To estimate the constraints on the kinetic mixing $\chi$ from the combined power excess $\Delta$ and their uncertainties $\sigma$, a Bayesian analysis was employed.
According to the Bayesian theorem, the conditional distribution of $\chi$ is
\begin{equation}
  \begin{aligned}
    p((\frac{\chi}{\chi_{\rm ref}})^{2}|\Delta) &= \frac{p(\Delta|(\frac{\chi}{\chi_{\rm ref}})^{2})}{\int_{0}^{+\infty} p(\Delta|(\frac{\chi}{\chi_{\rm ref}})^{2})\,d\chi},
    \label{Eq11}
  \end{aligned}
\end{equation}
where the distribution of $\Delta$ is assumed to be in a Gaussian form,
\begin{equation}
  p(\delta_{\rm c}|(\frac{\chi}{\chi_{\rm ref}})^{2}) = \frac{1}{\sqrt{2\pi}\sigma}\exp[-\frac{(\delta-(\frac{\chi}{\chi_{\rm ref}})^{2})^{2}}{2\sigma^{2}}].
  \label{Eq12}
\end{equation}
Therefore, the upper bounds on the kinetic mixing $\chi$ with a confidence level $P_{\rm cl}$ can be obtained by solving the equation
\begin{equation}
    \int_{0}^{\chi_{P_{\rm cl}}^2} p((\frac{\chi}{\chi_{\rm ref}})^{2}|\Delta) d\chi = P_{\rm cl}.
    \label{Eq13}
\end{equation}
In this study, we set $P_{\rm cl}=95\%$,
    and the resulting solutions are shown in Fig.~\ref{Figure4}.

\end{document}